\documentclass[namedreferences,hyperref,optionalrh,solaromanenum]{spr-sola}
\usepackage{lmodern}
\usepackage{graphicx}                    
\usepackage{color}                       

\chardef\us=`\_

\begin{document}

\begin{frontmatter}

\title{A Multi-Layer Model for Alfv\'en Wave Transmission in the Solar Atmosphere}

%
\author[addressref={aff1,aff2},corref,email={rolrin121@snu.ac.kr}]{\inits{K.-S.}\fnm{Kyoung-Sun}~\snm{Lee}\orcid{0000-0002-4329-9546}}
\author[addressref={aff1,aff2},email={jcchae@snu.ac.kr}]{\inits{J.}\fnm{Jongchul}~\snm{Chae}\orcid{0000-0002-7073-868X}}
\author[addressref={aff1},email={kss1196@snu.ac.kr}]{\inits{S.}\fnm{Soosang}~\snm{Kang}\orcid{0000-0002-3657-4845}}

%
\runningauthor{Lee et al.}
\runningtitle{A Multi-Layer Model for Alfv\'en Wave Transmission}

\address[id={aff1}]{Astronomy Program, Department of Physics and Astronomy, Seoul National University, Gwanak-gu, Seoul, 08826, Korea}
\address[id={aff2}]{Astronomy Research Center, Seoul National University, Gwanak-gu, Seoul, 08826, Korea}

\begin{abstract}
By making use of the Alfven wave solution in a medium with constant-gradient Aflven speed, we implement a multi-layer model to describe Alfv\'en wave propagation through a stratified solar atmosphere in which both density and magnetic field strength vary arbitrarily with height. An arbitrary Alfv\'en speed profile is approximated piecewise by constant gradient layers, with the wave variables matched across interfaces, allowing frequency-dependent transmission to be computed for realistic atmospheric structures. Applying the model to FAL-C (quiet Sun) and FAL-P (plage) atmospheric profiles, we find that the transmission is governed mainly by the cutoff-related structure and the effective dimensionless Alfv\'enic thickness of the atmosphere. The steeper Alfv\'en speed variation in FAL-P corresponds to a higher characteristic cutoff frequency and shifts the main transmission rise toward higher frequencies, whereas its smaller effective dimensionless thickness can make the low-frequency transmission slightly larger than in the FAL-C case. Overall, low-frequency Alfv\'en wave transmission from the chromosphere to the corona remains limited to only a few percent, indicating that reflection plays a dominant role in regulating wave energy transport. The height-dependent transmission shows strong sensitivity to the upper chromosphere and transition region, suggesting relevance to models of wave reflection and FIP fractionation, although local reflection rates and ponderomotive forces require further analysis of the wave fields. While nonlinear interactions and dissipative losses are not included, the multi-layer framework provides a practical and physically interpretable reference for linear Alfv\'en wave transmission through prescribed static solar atmospheres.
\end{abstract}

%
\begin{keyword}

\kwd{Waves, Alfven}
\kwd{Waves, Propagation}
\kwd{Magnetohydrodynamics}
\kwd{Chromosphere, Models}
\kwd{Corona, Models}
\kwd{Transition Region}

\end{keyword}


\end{frontmatter}

%
\section{Introduction \label{sec:intro}}

One of the long-standing questions in solar physics is how the outer atmosphere, including the chromosphere and corona, is heated. Among the proposed mechanisms, magnetohydrodynamic (MHD) waves are considered one of the most promising candidates for transporting energy from the lower atmosphere to the upper layers. In particular, Alfv\'en waves are of central importance because they can carry substantial energy along magnetic field lines with relatively low dissipation.

Recent high-resolution observations have revealed that Alfv\'enic transverse wave motions are ubiquitous throughout the solar atmosphere, from the chromosphere to the transition region and corona \citep{tomczyk_etal2007, depontieu_etal2007, mcintosh_etal2011, morton_etal2023}. Spectroscopic studies have further detected chromospheric Alfv\'enic waves in superpenumbral fibrils around a small sunspot \citep{chae_etal2022}, quiet region fibrils \citep{kwak_etal2023}, and active region fibrils associated with coronal abundance fractionation \citep{lee_etal2025}. These waves are observed across a wide range of spatial and temporal scales, suggesting that they may contribute significantly to the energy budget of the chromosphere, corona, and solar wind. However, it remains unclear how much of the wave energy generated in the lower atmosphere can actually be transmitted to coronal heights. This depends strongly on reflection and transmission through the stratified solar atmosphere.

The transmission of Alfv\'en waves in stratified atmospheres has been studied extensively. Early works established the fundamental picture of wave reflection and transmission in inhomogeneous media, beginning with reflection and refraction at discontinuities \citep{ferraro1954} and extending to stratified atmospheres \citep{ferraro_plumpton1958}. Subsequent studies further investigated wave propagation, reflection, and transport in stratified solar and stellar atmospheres and winds \citep{hollweg1978, heinemann_olbert1980, velli1993, cranmer_vanballegooijen2005}, showing that gradients in the Alfv\'en speed can lead to partial reflection of propagating waves. These studies demonstrated that low-frequency waves are preferentially reflected, while transmission generally increases with frequency. In particular, \citet{velli1993} formulated the problem in density-weighted Els\"asser variables, obtained an exact solution for a linear Alfv\'en speed profile, and described propagation through more general profiles using a time-ordered propagator and the Magnus expansion. That work also discussed transmission features associated with discontinuities in the profile gradient. These results provide the basis for relating a layer-matching calculation to the propagation problem in a continuous atmosphere.

More recently, numerical studies by \citet{soler_etal2017, soler_etal2019} investigated Alfv\'en wave transmission through the stratified solar atmosphere and showed that both reflection and dissipation are crucial in determining the efficiency of wave energy transport. Related studies have further emphasized the importance of mode conversion, reflection, frequency-dependent damping, and the possible influence of background flows in structured atmospheres \citep{cally2012, cally2022, morton_etal2023, soler2025, morton_soler2025, alshehri_etal2025}. Reflection dominates in the low-frequency regime, where strong Alfv\'en speed gradients preferentially reflect incident waves, while dissipation becomes increasingly important at higher frequencies through mechanisms such as Ohmic diffusion, ion--neutral interactions, and phase mixing. Consequently, only a small fraction of the wave energy generated in the lower atmosphere is transmitted to the corona.

In an analytical approach, \citet{chae_lee2023} presented an exact solution for Alfv\'en wave propagation in a constant gradient layer, where the Alfv\'en speed varies linearly along magnetic field lines. Even though this solution was obtained independently of \citet{velli1993} with different variables and different parameters, it is essentially the same as the solution previously obtained by \citet{velli1993}. Using the new form of the solution, \citet{chae_lee2023} successfully demonstrated that the transmission is governed mainly by the Alfv\'enic cutoff frequency and the dimensionless Alfv\'enic thickness of the layer. For upward transmission from the chromosphere to the corona, the low-frequency transmission is only on the order of a few to 10 $\%$, indicating that reflection plays a dominant role in regulating upward wave energy transport. However, its direct application to realistic solar atmospheres is limited by the use of a single constant gradient layer.

In this work, we implement this layer approach in a multi-layer model for Alfv\'en wave propagation in a realistically stratified solar atmosphere. In this framework, an arbitrary Alfv\'en speed profile is approximated by piecewise constant gradient layers, with the wave variables matched across interfaces using a transfer-matrix formulation. This approach allows us to incorporate realistic density and magnetic field stratifications. The resulting model provides a physically transparent and computationally efficient method for evaluating the frequency-dependent transmission of Alfv\'en waves under realistic conditions. We apply this method to representative solar atmospheric models \citep{fontenla_etal1993}, including the quiet Sun (FAL-C) and plage (FAL-P) atmospheres.

This paper is organized as follows. Section~\ref{sec:method} introduces the analytical solution in a constant gradient layer and describes the multi-layer transfer-matrix formulation for an arbitrary Alfv\'en speed profile. Section~\ref{sec:results} tests the method using an exponential Alfv\'en speed profile and applies it to the FAL-C and FAL-P solar atmospheric models. Section~\ref{sec:discussion} summarizes the main findings and discusses their implications.

\section{Methods \label{sec:method}}

\begin{figure}
\centering
\includegraphics[width=0.95\textwidth]
{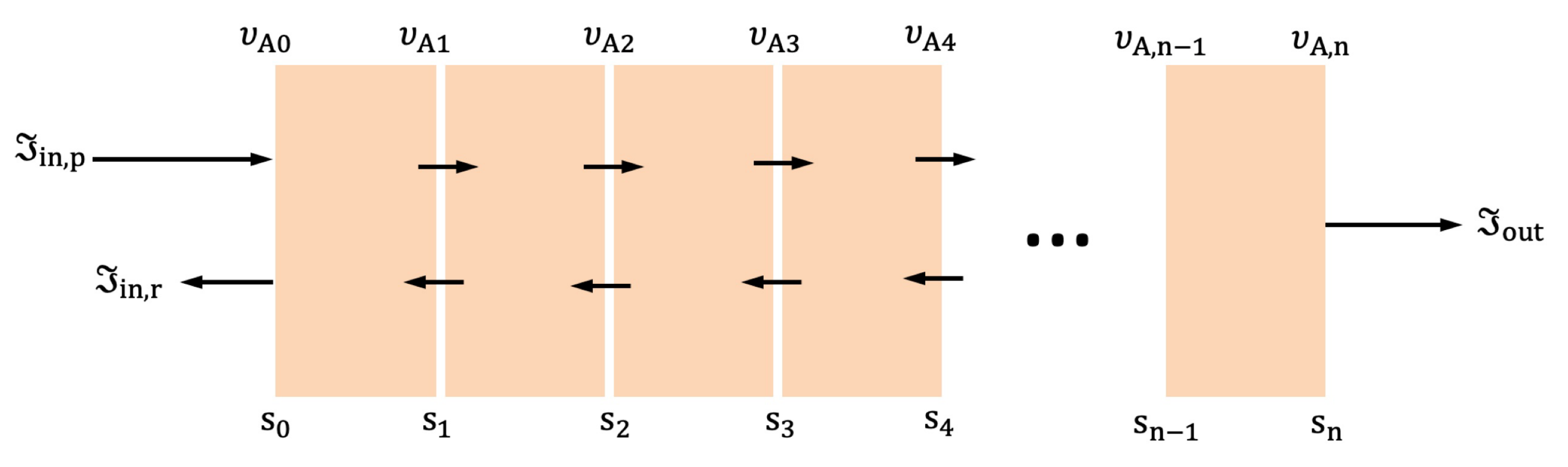}
\caption{Schematic illustration of the multi-layer model. The stratified atmosphere is approximated by $N$ constant gradient layers bounded by $s_0, s_1, \dots, s_N$, with Alfv\'en speeds $v_{A,0}, v_{A,1}, \dots, v_{A,N}$ specified at the interfaces. Incident, reflected, and transmitted wave components are connected successively across the layer boundaries.} 
\label{fig:multi_layer}
\end{figure}

\subsection{Analytic Solution in a Constant Gradient Layer}

We summarize the analytical solution for Alfv\'en waves in a constant gradient layer in the notation of \citet{chae_lee2023}. We also briefly describe how this solution can be compared with the original solution of \citet{velli1993}. We consider linear Alfv\'en wave propagation along a one-dimensional magnetic flux tube in a static background atmosphere. Let $s$ be the coordinate along the magnetic field line. The background Alfv\'en speed is defined as
\begin{equation}
v_A(s) = \frac{B(s)}{\sqrt{4\pi\rho(s)}},
\end{equation}
where $B(s)$ is the background magnetic field and $\rho(s)$ is the mass density.

A constant gradient layer is defined as a medium where $v_A$ varies linearly with $s$, so that $dv_A/ds$ is constant. The layer is then characterized by the Alfv\'enic cutoff frequency
\begin{equation}
\omega_c \equiv \frac{1}{2}\frac{dv_A}{ds}.
\end{equation}

It is useful to introduce the dimensionless variable
\begin{equation}
\tau \equiv \int_{s_0}^{s} \frac{|\omega_c|}{v_A}\,ds ,
\end{equation}
which provides a convenient coordinate for describing wave propagation through the layer. In a constant gradient layer, integration gives
\begin{equation}
v_A(s) = v_{A,0}\left[1+\frac{2\omega_c}{v_{A,0}}(s-s_0)\right],
\end{equation}
and
\begin{equation}
\tau = \frac{1}{2}\left|\ln\left(\frac{v_A}{v_{A,0}}\right)\right| .
\end{equation}
The dimensionless coordinate $\tau$ therefore measures the change in the Alfv\'en speed across the layer through the ratio of Alfv\'en speeds, $v_A/v_{A,0}$, rather than through the geometrical distance alone. In a uniform Alfv\'en-speed medium, where $v_A=v_{A,0}$, the dimensionless coordinate does not increase and $\tau=0$.

Following \citet{chae_lee2023}, we use the density-scaled magnetic fluctuation
\begin{equation}
b \equiv \frac{B_1}{\sqrt{4\pi\rho}},
\end{equation}
and introduce the Els\"asser variables $z_\pm \equiv v \pm b$. The analytical solution is expressed in terms of the density-weighted variables $\rho^{1/4}v$ and $\rho^{1/4}b$. For monochromatic waves with time dependence $\exp(-i\omega t)$, the solution can be written as
\begin{equation}
\rho^{1/4}v =
\left[
(1+iq)e^{i\sigma\tau}C
+
(1-iq)e^{-i\sigma\tau}D
\right]e^{-i\omega t},
\end{equation}
\begin{equation}
\rho^{1/4}b =
\left[
(-1+iq)e^{i\sigma\tau}C
+
(1+iq)e^{-i\sigma\tau}D
\right]e^{-i\omega t},
\end{equation}
where $C$ and $D$ are coefficients determined by boundary conditions, and
\begin{equation}
\sigma \equiv \left[\left(\frac{\omega}{\omega_c}\right)^2-1\right]^{1/2},
\qquad
q \equiv \frac{\omega_c}{\omega+\sigma|\omega_c|}.
\end{equation}

The solution specified in Eqs (7) and (8) may be essentially the same as Eq (12) of Velli(1993) despite the apparent difference in the equations.   Note that $\rho^{1/4} z_\pm$, $\sigma$ and $\tau$ in our notation are equal to $ z^{\mp}$, $\Omega$ and $\phi/\Omega$ in \citet{velli1993}. The coefficients $C$ and $D$ describe the two independent wave components in the layer. In the high-frequency regime, $\omega>|\omega_c|$, these components approach progressive and regressive waves. In the low-frequency regime, $\omega<|\omega_c|$, $\sigma$ becomes imaginary and the solution becomes evanescent. The spatial variation of $v_A$ couples the two components, and the parameter $q$ represents the effect of internal reflection. Once appropriate boundary conditions are imposed, this solution yields the transmission of the layer as a function of frequency. Thus, the constant gradient solution provides an analytical description of reflection and transmission controlled mainly by the cutoff frequency and the dimensionless thickness of the layer.

It should be noted that the above expressions give $\rho^{1/4}v$ and $\rho^{1/4}b$, rather than $v$ and $b$ directly. This is also the reason why \citet{velli1993} adopted the primary variables  $z^{\mp}$ which correspond to $\rho^{1/4} z_{\pm}$ in our notation. Once the density profile $\rho(s)$ is specified, the physical velocity and magnetic fluctuations are obtained straightforwardly. 

\subsection{Multi-Layer Solution}

We now extend the single-layer solution described above to a general atmosphere in which the Alfv\'en speed varies arbitrarily with position. As illustrated schematically in Figure~\ref{fig:multi_layer}, the medium is divided into $N$ layers along the same magnetic field line, and the $j$-th layer is bounded by two points $s_j$ and $s_{j+1}$. The Alfv\'en speed at these points is denoted by $v_{A,j}$ and $v_{A,j+1}$, respectively. Within each layer, the gradient of the Alfv\'en speed is assumed to be constant, so that the local cutoff frequency is given by
\begin{equation}
\omega_{c,j}
=
\frac{1}{2}
\frac{v_{A,j+1}-v_{A,j}}{s_{j+1}-s_j}.
\end{equation}

The Alfv\'en speed in the $j$-th layer is then approximated as
\begin{equation}
v_A(s)
=
v_{A,j}
\left[
1+
\frac{2\omega_{c,j}}{v_{A,j}}(s-s_j)
\right],
\end{equation}
and the corresponding dimensionless coordinate is
\begin{equation}
\tau
=
\tau_j
+
\frac{1}{2}
\left|
\ln\left(\frac{v_A}{v_{A,j}}\right)
\right|.
\end{equation}
Here $\tau_j$ denotes the value of $\tau$ at the lower boundary of the $j$-th layer.

Using the constant gradient solution, the wave variables in the $j$-th layer are written as
\begin{eqnarray}
\rho^{1/4}v_j(\tau,t)
&=&
\biggl[
(1+iq_j)e^{i\sigma_j\tau} C_j \nonumber\\
&& + (1-iq_j)e^{-i\sigma_j\tau} D_j 
\biggr] e^{-i\omega t},
\end{eqnarray}

\begin{eqnarray}
\rho^{1/4}b_j(\tau,t)
&=&
\biggl[
(-1+iq_j)e^{i\sigma_j\tau}C_j \nonumber\\
&& +
(1+iq_j)e^{-i\sigma_j\tau}D_j
\biggr]e^{-i\omega t},
\end{eqnarray}

where
\begin{equation}
\sigma_j
=
\left[
\left(\frac{\omega}{\omega_{c,j}}\right)^2-1
\right]^{1/2},
\qquad
q_j
=
\frac{\omega_{c,j}}{\omega+\sigma_j|\omega_{c,j}|}.
\end{equation}
The coefficients $C_j$ and $D_j$ specify the two independent wave components in the $j$-th layer. They are determined by the matching conditions at the interfaces and by the boundary conditions at the two ends of the medium.

At each interface $s=s_{j+1}$, we impose the continuity of $v$ and $b$, assuming that the background density is continuous across the interface. Then, the matching conditions are
\begin{equation}
v_j(\tau_{j+1},t)=v_{j+1}(\tau_{j+1},t),
\end{equation}
\begin{equation}
b_j(\tau_{j+1},t)=b_{j+1}(\tau_{j+1},t),
\end{equation}
for $j=0,\ldots,N-2$. These two conditions relate the coefficients $(C_j,D_j)$ in the $j$-th layer to $(C_{j+1},D_{j+1})$ in the next layer.

To write this relation explicitly, we express Eqs.~(13) and (14) in matrix form as
\begin{equation}
\left(
\begin{array}{c}
\rho^{1/4} v_j \\
\rho^{1/4} b_j
\end{array}
\right)
=
A_j(\tau)
\left(
\begin{array}{c}
C_j \\
D_j
\end{array}
\right)
e^{-i\omega t},
\end{equation}
where
\begin{equation}
A_j(\tau)=
\left(
\begin{array}{cc}
(1+iq_j)e^{i\sigma_j\tau} &
(1-iq_j)e^{-i\sigma_j\tau} \\
(-1+iq_j)e^{i\sigma_j\tau} &
(1+iq_j)e^{-i\sigma_j\tau}
\end{array}
\right).
\end{equation}
Since the background density is assumed to be continuous at the interface, the continuity of $v$ and $b$ is equivalent to the continuity of the density-weighted variables. Thus, at $s=s_{j+1}$,
\begin{equation}
A_j(\tau_{j+1})
\left(
\begin{array}{c}
C_j \\
D_j
\end{array}
\right)
=
A_{j+1}(\tau_{j+1})
\left(
\begin{array}{c}
C_{j+1} \\
D_{j+1}
\end{array}
\right).
\end{equation}
Equivalently, the matching conditions can be written in a transfer-matrix form,
\begin{equation}
\left(
\begin{array}{c}
C_{j+1} \\
D_{j+1}
\end{array}
\right)
=
M_j
\left(
\begin{array}{c}
C_j \\
D_j
\end{array}
\right),
\qquad
M_j=A_{j+1}^{-1}(\tau_{j+1})A_j(\tau_{j+1}),
\end{equation}
where $M_j$ is the transfer matrix across the interface between the $j$-th and $(j+1)$-th layers.

By applying the interface matrices successively, the coefficients in the uppermost layer can be related to those in the lowermost layer. The total transfer matrix through the full atmosphere is then obtained by multiplying the matrices of all interfaces,
\begin{equation}
\left(
\begin{array}{c}
C_{N-1} \\
D_{N-1}
\end{array}
\right)
=
M_{\rm tot}
\left(
\begin{array}{c}
C_0 \\
D_0
\end{array}
\right),
\qquad
M_{\rm tot}=M_{N-2}M_{N-3}\cdots M_0 .
\end{equation}
The transfer matrices above are related to the propagator formulation of \citet{velli1993}. After separating the time dependence $e^{-i\omega t}$, we write the wave amplitudes as $X(s)=(\rho^{1/4}v,\rho^{1/4}b)^t$.
Within layer $j$, $X(s)=A_j(s)c_j$, where $c_j=(C_j,D_j)^t$ and $A_j(s)$ is the layer matrix evaluated at position $s$.
The propagator connecting the two ends of the layer is
\begin{equation}
P_j=A_j(s_{j+1})A_j(s_j)^{-1}.
\end{equation}
Combining these propagators gives
\begin{equation}
P_{\rm full}=P_{N-1}\cdots P_0
=A_{N-1}(s_N)M_{\rm tot}A_0(s_0)^{-1}.
\end{equation}
Thus, the coefficient transfer matrix and the state propagator are related by the basis matrices at the two boundaries. Changing to the Els\"asser basis connects this expression to the propagator of \citet{velli1993}, with the plus/minus convention stated above. For a linear Alfv\'en speed profile, the commutator terms of the Magnus expansion vanish and the layer propagator is exact. We use a piecewise linear approximation to the prescribed Alfv\'en speed profile.

The interface conditions provide $2N-2$ equations for the $2N$ coefficients $C_j$ and $D_j$ $(j=0,\ldots,N-1)$. Therefore, two additional equations are required and can be obtained by specifying boundary conditions at $s_0$ and $s_N$.

In this study, we use transmitting boundary conditions to calculate the wave transport property of the atmosphere. An incident progressive wave is specified at the lower boundary, while no incoming wave is imposed from the upper boundary. This corresponds to an open upper boundary, where only the outgoing wave is allowed in the output region. These transmitting boundary conditions are written as
\begin{equation}
e^{i\sigma_0\tau_0}C_0
-
i q_0 e^{-i\sigma_0\tau_0}D_0
=
C_{\rm in},
\end{equation}
\begin{equation}
iq_{N-1}e^{i\sigma_{N-1}\tau_N}C_{N-1}
+
e^{-i\sigma_{N-1}\tau_N}D_{N-1}
=
0 .
\end{equation}
Here $C_{\rm in}$ represents the amplitude of the incident progressive wave from the input region $s<s_0$. The second condition imposes the absence of an incoming wave from the output region $s>s_N$.

The outgoing progressive wave in the output region is described by
\begin{equation}
C_{\rm out}
=
\left(1-q_{N-1}^{2}\right)
e^{i\sigma_{N-1}\tau_N}
C_{N-1}.
\end{equation}
The transmission coefficient is defined as the ratio of the outgoing wave flux at the upper boundary to the incident progressive wave flux at the lower boundary, with both fluxes measured per unit magnetic flux. In terms of the boundary coefficients, it is given by
\begin{equation}
\mathcal{T}
=
\left|
\frac{C_{\rm out}}{C_{\rm in}}
\right|^2 .
\end{equation}

This formulation allows the frequency-dependent transmission of an arbitrary Alfv\'en speed profile to be computed by combining analytical constant gradient solutions layer by layer.

\section{Results \label{sec:results}}

\begin{figure}
\centering
\includegraphics[width=0.9\textwidth]
{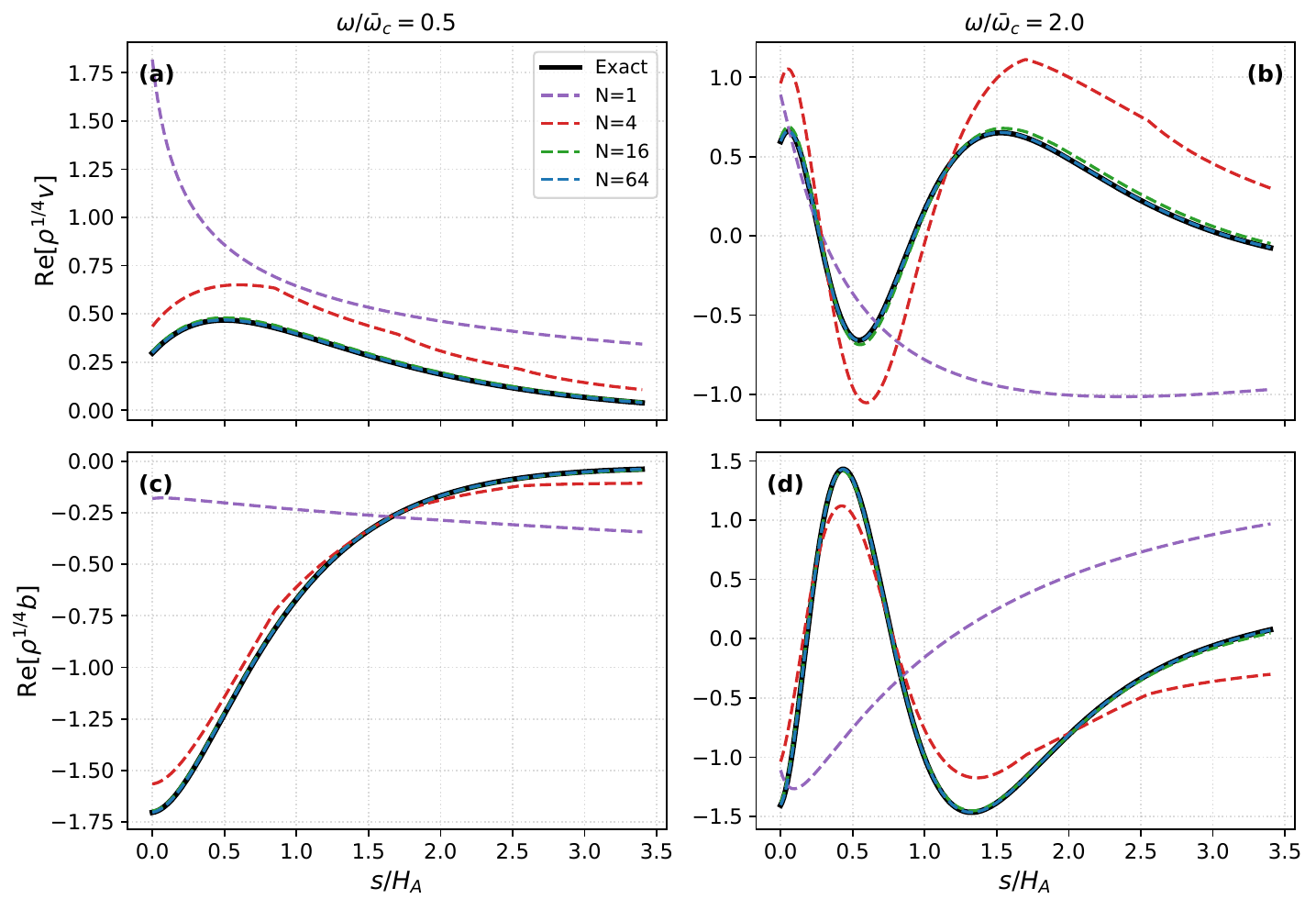}
\caption{Comparison of the exact and multi-layer wave solutions for the exponential Alfv\'en speed profile. The exact solution (black solid curves) is computed from the Hankel function solution under transmitting boundary conditions, and the multi-layer solution (dashed curves) is obtained using the same boundary conditions. The horizontal axis denotes the dimensionless distance $s/H_A$, where $H_A$ is the Alfv\'en speed scale height. Panels (a) and (b) show the comparison of the real part of $\rho^{1/4}v$ for the low- and high-frequency cases, $\omega/\bar{\omega}_c=0.5$ and 2.0, respectively, with different layer resolutions. Panels (c) and (d) show the corresponding comparison for the real part of $\rho^{1/4}b$.} 
\label{fig:exp_velocity}
\end{figure}

\subsection{Test: Exponential Alfv\'en Speed Profile}

Before applying the multi-layer model to realistic solar atmospheric structures, we first test the method using an exponential Alfv\'en speed profile. This test is useful because the exact analytical solution for Alfv\'en waves in an exponential Alfv\'en speed profile is already known and was presented by \citet{hollweg1984}. Therefore, the exponential profile provides a benchmark for evaluating how accurately the multi-layer construction reproduces a continuous atmosphere.

We consider an Alfv\'en speed profile of the form
\begin{equation}
v_A(s)=v_{A,0}\exp\left(\frac{s}{H_A}\right),
\end{equation}
where $H_A$ is the scale height of the Alfv\'en speed. The exact solution for this exponential profile can be written in terms of Hankel functions. Following the form used by \citet{hollweg1984}, and rewritten in a form compatible with the density-weighted variables introduced in Section~\ref{sec:method}, the solution is expressed as
\begin{equation}
\rho^{1/4}v =
\left(\frac{v_A}{v_{A,0}}\right)^{-1/2}
\left[
cH_0^{(2)}(\xi)
+
dH_0^{(1)}(\xi)
\right]
e^{-i\omega t},
\end{equation}
\begin{equation}
\rho^{1/4}b =
i
\left(\frac{v_A}{v_{A,0}}\right)^{-1/2}
\left[
cH_1^{(2)}(\xi)
+
dH_1^{(1)}(\xi)
\right]
e^{-i\omega t},
\end{equation}
where
\begin{equation}
\xi=\frac{H_A\omega}{v_A}.
\end{equation}
Here $H_n^{(1)}$ and $H_n^{(2)}$ $(n=0,1)$ are the Hankel functions of order $n$ of the first and second kinds, respectively. The coefficients $c$ and $d$ represent the amplitudes of the progressive waves propagating in the direction of increasing $s$ and the regressive waves propagating in the opposite direction, respectively.

If the geometrical thickness of the exponential layer is denoted by $s_M$, we define the mean cutoff frequency as
\begin{equation}
\bar{\omega}_c
=
\frac{1}{2}
\frac{v_{A,0}}{s_M}
\left[
\exp\left(\frac{s_M}{H_A}\right)-1
\right],
\end{equation}
and the dimensionless thickness as
\begin{equation}
\tau_M=\frac{1}{2}\frac{s_M}{H_A}.
\end{equation}
Following the benchmark setup of \citet{chae_lee2023}, we normalize time and distance by setting $\bar{\omega}_c=1$ and $H_A=1$. We adopt $\tau_M=1.7$, which gives $s_M=3.4$ and $v_{A,0} \simeq 0.23$.

We approximate this exponential profile by dividing the medium into $N$ constant gradient layers, and apply the multi-layer formulation described in Section~\ref{sec:method}. For both the exact exponential solution and the multi-layer solution, we impose the same transmitting boundary conditions. An incident progressive wave is specified at the lower boundary, while no incoming wave is imposed from the upper boundary. The amplitude of the incident wave is normalized to unity without loss of generality. Under these conditions, the coefficients $c$ and $d$ in the exact solution, and the coefficients $C_j$ and $D_j$ in the multi-layer solution, are determined separately for each frequency.

We first compare the wave solutions obtained from the exact and multi-layer methods. For this purpose, we examine the real parts of the density-weighted variables $\rho^{1/4}v$ and $\rho^{1/4}b$ at two representative frequencies, $\omega/\bar{\omega}_c=0.5$ and 2.0, corresponding to low- and high-frequency waves, respectively. We repeat the comparison for several values of $N$ to examine the convergence of the multi-layer approximation. Figure~\ref{fig:exp_velocity} shows that the reconstructed multi-layer solution approaches the exact Hankel function solution as the number of layers increases. The agreement improves for finer segmentation because each constant gradient layer better approximates the local variation of the exponential Alfv\'en speed profile. The transmission accuracy over a frequency interval is quantified separately below. 

\begin{figure}
\centering
\includegraphics[width=0.95\textwidth,height=0.78\textheight,keepaspectratio]
{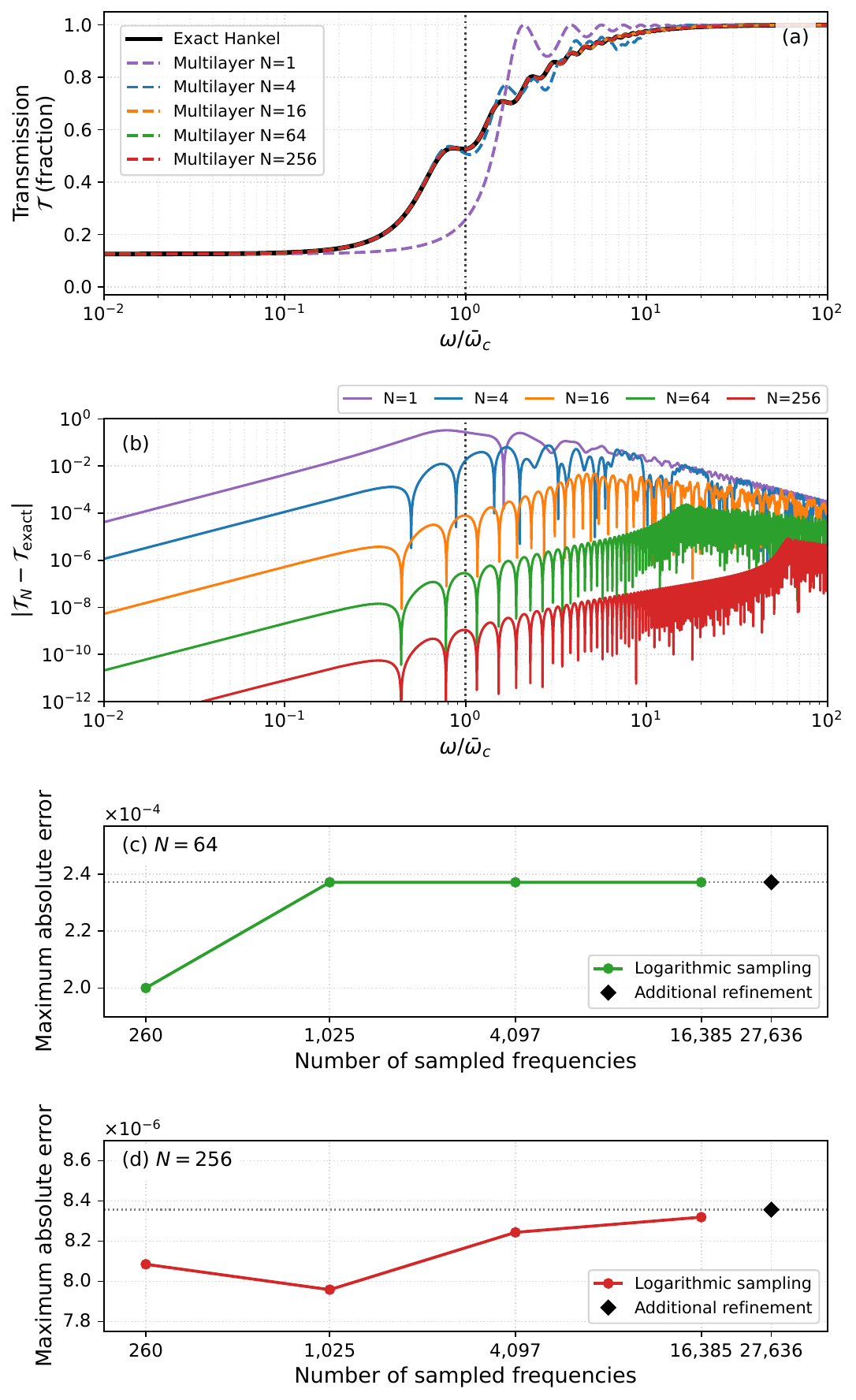}
\caption{Frequency-dependent transmission and numerical convergence
for the exponential Alfv\'en speed profile. (a) Exact Hankel transmission (black solid curve) and multi-layer results for $N=1,4,16,64,$ and 256 (dashed curves). (b) Absolute transmission errors. (c) Maximum sampled error versus frequency sample count at fixed $N=64$. (d) The same comparison at $N=256$, with a different vertical scale. Circles denote logarithmic grids. Black diamonds denote the combined refinement at higher frequencies and around selected local features. Horizontal dotted lines mark the refined estimates. Transmission and errors are fractions. All solutions use transmitting boundary conditions. Vertical dotted lines in (a) and (b) mark $\omega/\bar{\omega}_c=1$.}
\label{fig:exp_transmission}
\end{figure}

Figure~\ref{fig:exp_transmission} compares the transmission and absolute errors for $N=1,4,16,64,$ and 256 over $0.01\leq\omega/\bar{\omega}_c\leq100$ in panels (a) and (b), and tests the frequency-sampling sensitivity at fixed $N=64$ and 256 in panels (c) and (d), respectively. Coarse layers introduce peaks associated with jumps in the profile gradient \citep{velli1993}. We tested 260, 1,025, 4,097, and 16,385 logarithmically spaced frequencies, then added 8,193 uniform samples over $10\leq\omega/\bar{\omega}_c\leq100$ and local refinement around error peaks and rapidly varying transmission, giving 27,636 distinct samples per $N$. The refined maximum absolute errors are $2.4\times10^{-4}$ for $N=64$ and $8.4\times10^{-6}$ for $N=256$. Relative to the 16,385 point grids, the maxima increase by only $3.36\times10^{-10}$ and $3.74\times10^{-8}$, respectively. These are sampled and locally refined estimates, not rigorous all-frequency bounds. Frequency refinement changes the estimated maximum error, not the solution at a fixed frequency.

This benchmark test demonstrates that the multi-layer method can reproduce both the internal wave structure and the transmission properties of a continuous Alfv\'en speed profile when a sufficient number of layers is used. It therefore validates the method before applying it to the FAL-C and FAL-P atmospheric models in the following sections.

\subsection{Alfv\'en Speed Profiles from Solar Atmospheric Models}

After validating the multi-layer method using the exponential benchmark model, we apply the same formulation to semi-empirical solar atmospheric models. We use the FAL-C and FAL-P models of \citet{fontenla_etal1993} as representative quiet-Sun and plage atmospheric stratifications, respectively. Since the original FAL models do not directly provide the full atmospheric structure required for the present transmission calculation up to the lower corona, we extend the density and temperature profiles as prescribed by \citet{chae_lee2023}. 

For the FAL-C case, the density and temperature structures in the chromosphere and below are taken from the FAL-C model. The density profile is extended into the corona by assuming hydrostatic equilibrium with a prescribed temperature profile that is smoothly connected to the transition region and reaches the prescribed temperature $T_{\rm co}=1.0\times10^6~$K at 3000 km above the highest original tabulated height. For the FAL-P case, we follow the same procedure using the FAL-P lower-atmospheric stratification and adopt $T_{\rm co}=2.0\times10^6~$K. The magnetic field strength is prescribed to decrease with height in the chromosphere and to become uniform in the transition region and corona. We adopt $B_{\rm co}=20~$G for the FAL-C case and $B_{\rm co}=100~$G for the FAL-P case, with $B_0/B_{\rm co}=5$ in both cases. Using these density and magnetic field profiles, we construct the Alfv\'en speed profile along the vertical direction. The plotted height is $z=h-h_0$, with $h_0=2200$ km for FAL-C and 1739.1 km for FAL-P. The calculation domains are $-1400\leq z\leq3000$ km and $-1000\leq z\leq3000$ km, respectively.

At the layer boundaries, we interpolate $B$ and $\rho$ separately and calculate $v_A=B/\sqrt{4\pi\rho}$. Within each layer, $v_A$ is approximated as a linear function of height.

\begin{figure}
\centering
\includegraphics[width=0.9\textwidth]
{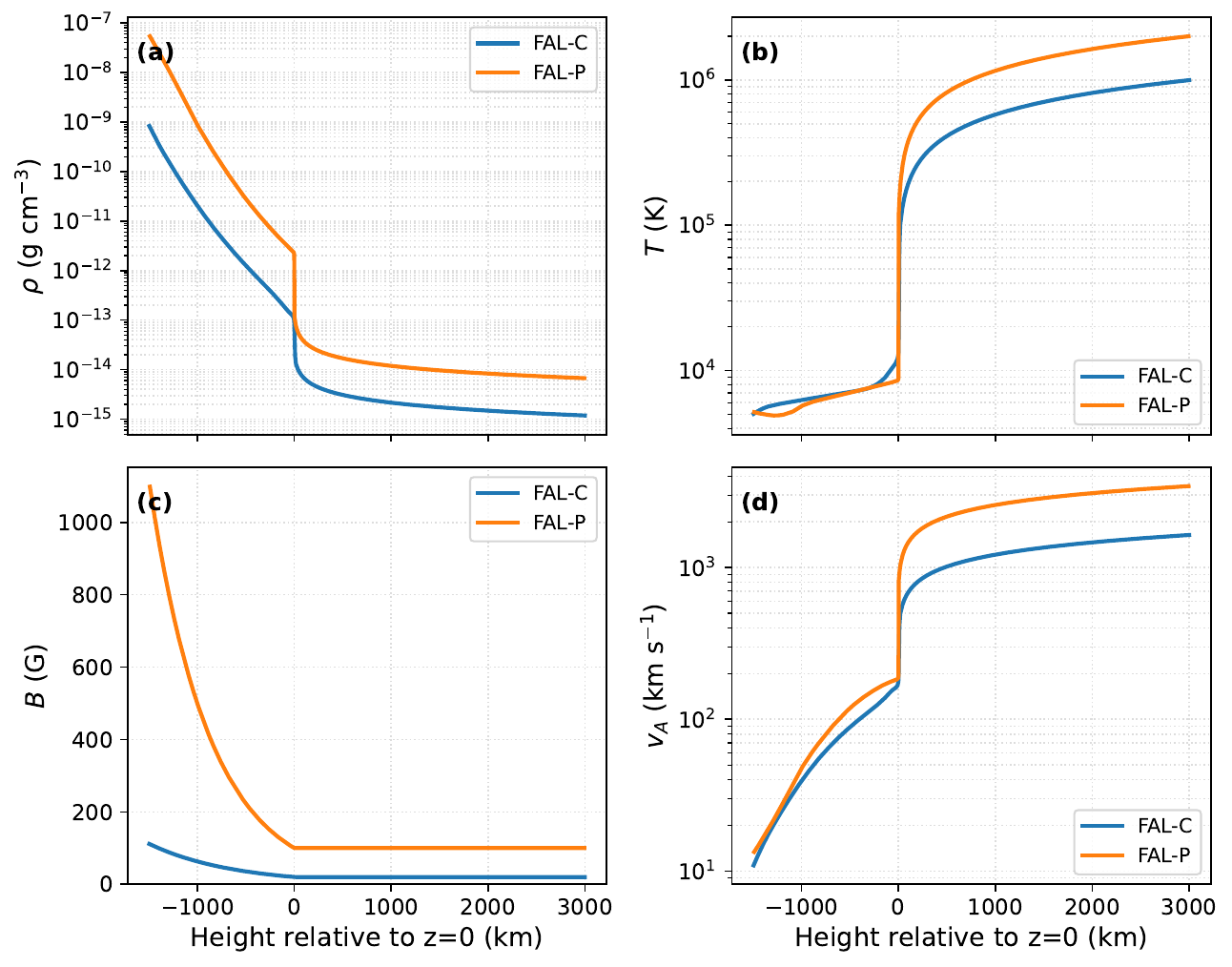}
\caption{
Atmospheric profiles used for the transmission calculations. The lower atmospheric density and temperature stratifications are based on the FAL-C and FAL-P semi-empirical models, while their coronal extensions and magnetic field profiles follow the prescription of \citet{chae_lee2023}. Panels show the height variations of (a) mass density, (b) temperature, (c) magnetic field strength, and (d) Alfv\'en speed. 
}
\label{fig:fal_profiles}
\end{figure}

Figure~\ref{fig:fal_profiles} compares the density, temperature, magnetic field strength, and Alfv\'en speed profiles as a function of height for the FAL-C and FAL-P cases. These profiles provide the input atmospheric structures for the multi-layer transmission calculations. The FAL-P case has a stronger prescribed magnetic field than the FAL-C case, but it also has a different density structure associated with the plage atmosphere. Since the Alfv\'en speed is determined by both $B$ and $\rho$, these differences lead to distinct Alfv\'en speed profiles. In particular, the transition region produces rapid variations in $v_A$, which are expected to play a major role in the reflection and transmission of Alfv\'en waves.

\begin{table}
\caption{Representative Alfv\'en speed related quantities for the FAL-C and FAL-P atmospheric models. The values are calculated using $N=64$ constant gradient layers. The quantity $\tau_{\mathrm{tot}}$ is the total dimensionless Alfv\'enic thickness summed over all layers, and $f_{c,\mathrm{ref}}$ is the global reference cutoff frequency expressed in mHz.}
\label{tab:fal_model_parameters}
\begin{tabular*}{0.65\textwidth}{lcc}
\hline
Model & $\tau_{\mathrm{tot}}$ & $f_{c,\mathrm{ref}}$ [mHz] \\
\hline
FAL-C & 2.35 & 29.4 \\
FAL-P & 2.15 & 67.6 \\
\hline
\end{tabular*}
\end{table}

To characterize the Alfv\'en speed profiles with compact diagnostic quantities, we
compute the total dimensionless Alfv\'enic thickness of the multi-layer atmosphere.
For the $j$-th constant gradient layer, the dimensionless thickness is
\begin{equation}
\Delta \tau_j =
\frac{1}{2}
\left|
\ln\left(\frac{v_{A,j+1}}{v_{A,j}}\right)
\right| ,
\end{equation}
and the total dimensionless thickness is
\begin{equation}
\tau_{\mathrm{tot}} =
\sum_{j=0}^{N-1} \Delta \tau_j .
\end{equation}
We also define a global reference cutoff frequency for each atmospheric model by
treating the full modeled atmosphere as a single linear-gradient layer,
\begin{equation}
\omega_{c,\mathrm{ref}}
=
\frac{1}{2}
\frac{v_A(s_{\mathrm{top}})-v_A(s_{\mathrm{bottom}})}
     {s_{\mathrm{top}}-s_{\mathrm{bottom}}}.
\end{equation}
For comparison with observed solar wave periods, we express this angular frequency scale as a frequency in mHz and denote it by $f_{c,\mathrm{ref}}$. For the vertical FAL-C and FAL-P applications considered here, $s$ corresponds to the height coordinate $z$. We emphasize that $f_{c,\mathrm{ref}}$ is not the maximum of the layer-by-layer local cutoff frequencies $\omega_{c,j}$, but a global reference value used to represent the characteristic cutoff scale of each atmospheric profile.

Table~\ref{tab:fal_model_parameters} summarizes the total dimensionless Alfv\'enic thickness and the global reference cutoff frequency for the two atmospheric models. The FAL-P case has a larger characteristic cutoff frequency than the FAL-C case, reflecting its steeper Alfv\'en speed variations. In contrast, the total dimensionless Alfv\'enic thickness is slightly smaller in the FAL-P case, consistent with its larger low-frequency limiting transmission.

\begin{figure}
\centering
\includegraphics[width=0.9\textwidth]
{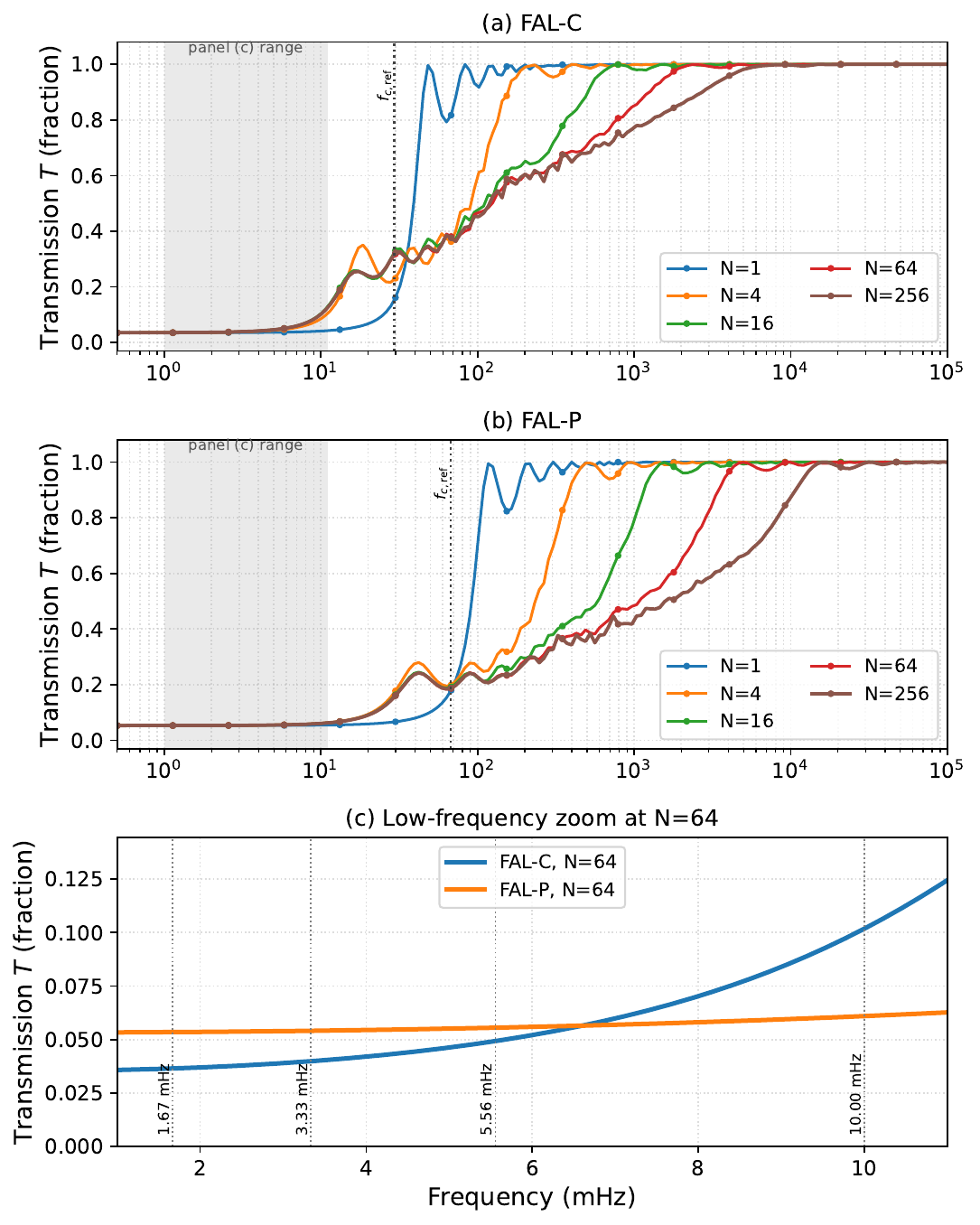}
\caption{
Frequency-dependent Alfv\'en wave transmission for the FAL-C and FAL-P atmospheric profiles. Panels (a) and (b) show the transmission coefficient as a function of frequency, $f=\omega/2\pi$, for different numbers of constant gradient layers, $N=1,4,16,64$, and 256, for the FAL-C and FAL-P cases, respectively. The vertical dotted lines in panels (a) and (b) indicate the reference cutoff frequency $f_{c,ref}$. Panel (c) shows a low-frequency zoom of the N=64 results, with representative chromospheric wave frequencies indicated by vertical dotted lines.
}
\label{fig:fal_transmission}
\end{figure}

Figure~\ref{fig:fal_transmission} shows the frequency-dependent transmission calculated for the FAL-C and FAL-P profiles. We first examine how the solution changes with the number of constant gradient layers. In both atmospheric models, the low-frequency transmission converges rapidly as $N$ increases. The solutions with $N=64$ and $N=256$ are nearly indistinguishable in the low-frequency range, including the representative chromospheric frequencies up to 10 mHz. Over 0.001--10 mHz, the maximum absolute differences between the $N=64$ and $N=256$ results are $3.1\times10^{-4}$ for FAL-C and $2.5\times10^{-5}$ for FAL-P. Since this difference is negligible for the present analysis, we use the $N=64$ results for the low-frequency zoom and for the representative values listed in Table~\ref{tab:representative_transmission}. 
At higher frequencies, the transmission curves remain more sensitive to the layer resolution, because finer segmentation resolves the steep transition region variation of the Alfv\'en speed more sharply. This can produce larger local cutoff frequencies in the layers containing the sharp gradient, which may allow reflection to persist to higher frequencies and shift the approach to near-unity transmission toward higher frequencies. The high-frequency curves illustrate the dependence on layer resolution, while the quantitative convergence assessment here focuses on frequencies up to 10 mHz.

As an additional validation, we compare the calculated transmission with the low-frequency limit of \citet[][Equation (16)]{velli1993},
\begin{equation}
\mathcal{T}_0=
\frac{4v_{A,b}v_{A,t}}{(v_{A,b}+v_{A,t})^2},
\end{equation}
where $b$ and $t$ denote the bottom and top boundaries, respectively. For a constant gradient layer, this expression is equivalent to Equation (53) of \citet{chae_lee2023}. As the frequency decreases toward zero, the numerical transmission approaches the theoretical values of approximately 0.035 for FAL-C and 0.053 for FAL-P.

To connect these curves with representative chromospheric wave periods, Table~\ref{tab:representative_transmission} lists the final transmission values at selected frequencies from the $N=64$ calculation. The selected frequencies range from 1.7 to 10.0 mHz, corresponding to periods from 10 to 1.7 minutes, and are indicated by the vertical dotted lines in panel (c) of Figure~\ref{fig:fal_transmission}. These values provide representative transmission estimates for chromospheric wave periods and summarize the frequency-dependent transition.

The transmission curves show three characteristic frequency ranges. At very low frequencies, below about 3.3 mHz, the transmission remains small in both atmospheric models, at the level of only a few percent. This indicates that long-period Alfv\'en waves are strongly reflected by the steep Alfv\'en speed gradients in the chromosphere and transition region. Around the intermediate frequency of 5.6 mHz, the transmission is still low but begins to increase, indicating the onset of the transition from the strongly reflected regime toward more efficient transmission. At frequencies above 10 mHz, the transmission begins to increase more rapidly toward unity, although the frequency range over which this rise occurs depends on the atmospheric model and on how sharply the transition region structure is resolved.

The two atmospheric models show systematic differences. In the FAL-P case, the rise of the transmission curve is shifted toward higher frequencies, indicating a larger effective cutoff associated with the steeper Alfv\'en speed structure. At the representative frequencies, the FAL-P case shows slightly larger transmission than the FAL-C case at 1.7, 3.3, and 5.6 mHz, whereas the FAL-C case becomes larger at 10.0 mHz. This behavior shows that the relative transmission between the two models is not determined by the cutoff frequency alone. Although the FAL-P model has a larger characteristic cutoff frequency, it also has a slightly smaller total dimensionless Alfv\'enic thickness. The slightly smaller dimensionless thickness of FAL-P is consistent with its larger low-frequency limiting transmission. At higher frequencies, the transmission also depends on how the Alfv\'en speed varies within the atmosphere. Thus, the larger reference cutoff of FAL-P helps characterize the difference between the two profiles, but does not alone explain why FAL-C has a larger transmission at 10.0 mHz. Both the cutoff-related structure and the dimensionless thickness should therefore be considered together with the internal Alfv\'en speed profile.

\begin{figure}
\centering
\includegraphics[width=0.9\textwidth]
{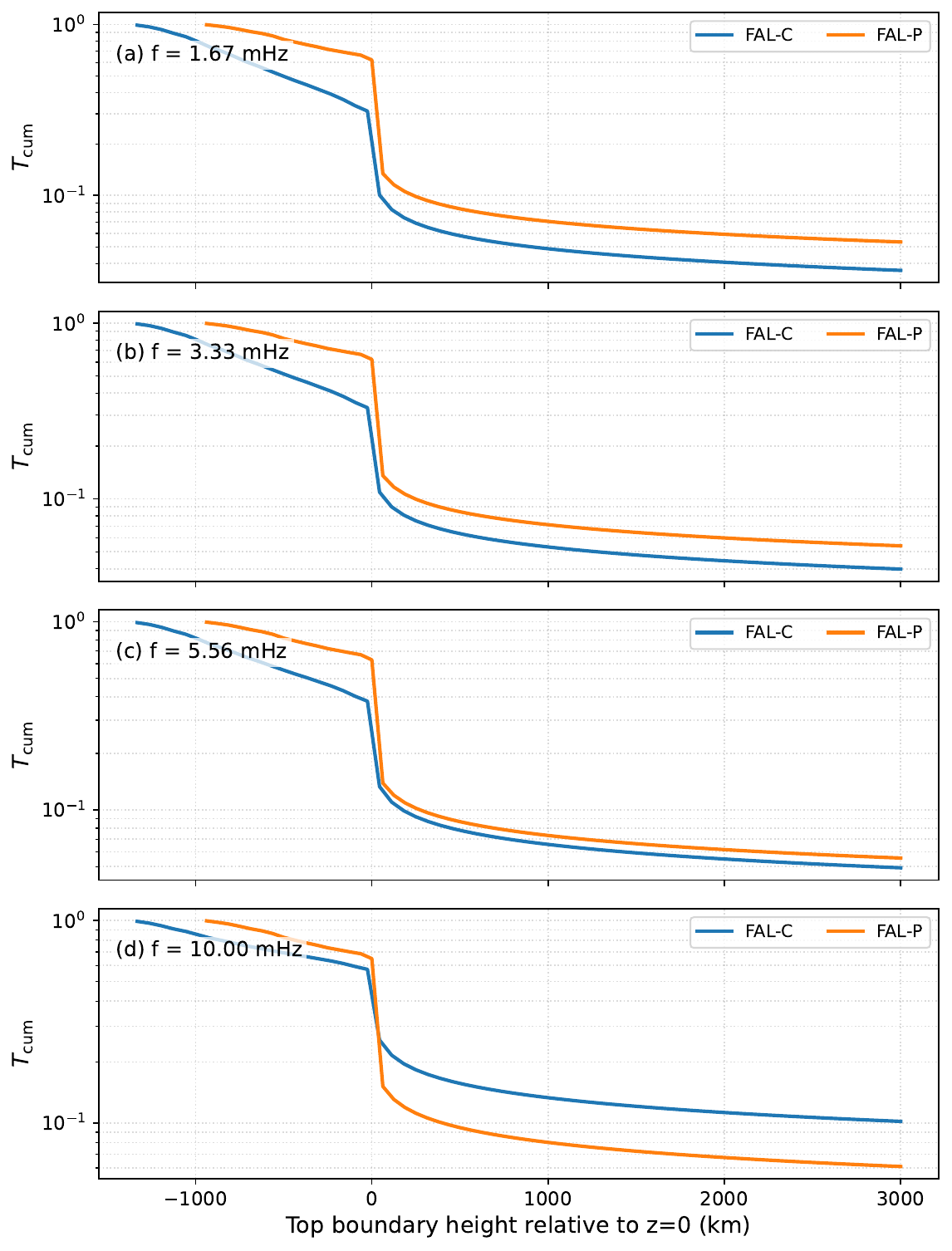}
\caption{
Cumulative Alfv\'en wave transmission for the FAL-C and FAL-P atmospheric profiles as a function of the upper boundary height. Each panel shows $\mathcal{T}_{\rm cum}$ at a fixed wave
frequency: (a) 1.67 mHz, (b) 3.33 mHz, (c) 5.56 mHz, and (d) 10.00 mHz. For each upper-boundary height, transmission from the fixed lower boundary to that height is calculated using the same
transmitting boundary condition.
}
\label{fig:cumulative_transmission}
\end{figure}

We further examine where the transmission is mainly reduced by computing the cumulative transmission as a function of the upper boundary height. For each selected frequency, the transmission is recalculated by setting the upper boundary at different heights while keeping the same lower boundary. Figure~\ref{fig:cumulative_transmission} shows the resulting cumulative transmission, $T_{\rm cum}$, for the FAL-C and FAL-P profiles. In both models, $T_{\rm cum}$ decreases most rapidly as the upper boundary is raised through the upper chromosphere and transition region. Although the model excludes dissipation and the changes in $T_{\rm cum}$ do not quantify reflection within individual layers, the results indicate that these atmospheric layers play an important role in regulating the overall transmission.

\begin{table}
\caption{
Final transmission values at representative wave frequencies calculated using $N=64$ constant gradient layers.
}
\label{tab:representative_transmission}
\begin{tabular}{cccc}
\hline
Period [min] & $f$ [mHz] & $\mathcal{T}$ (FAL-C) [\%] & $\mathcal{T}$ (FAL-P) [\%] \\
\hline
10.0 & 1.7  & 3.6 & 5.3 \\
5.0 & 3.3  & 4.0 & 5.4 \\
3.0 & 5.6  & 4.9 & 5.6 \\
1.7 & 10.0 & 10.2 & 6.1 \\
\hline
\end{tabular}
\end{table}

\section{Discussion and Summary \label{sec:discussion}}

In this study, we constructed a multi-layer model to estimate the transmission of Alfv\'en waves through stratified solar atmospheric structures. The model implements the linear profile solution and propagator formulation of \citet{velli1993}, using the notation of \citet{chae_lee2023}, by dividing the atmosphere into a sequence of constant gradient layers. The exponential benchmark test confirms that the multi-layer solution converges toward the exact analytical solution, both in the internal wave structure and in the frequency dependent transmission, over the tested frequency range as the number of layers increases. We also found that the 64 multi-layer solution is usually good enough for waves with frequencies <10 mHz in the solar atmosphere.

The application to the FAL-C and FAL-P atmospheric models shows that only a small fraction of low-frequency Alfv\'en wave energy is transmitted to the upper boundary. For the representative wave periods considered here, the transmission ranges from a few percent to about 10\%. This indicates that reflection in the chromosphere and transition region strongly regulates the upward transport of Alfv\'en wave energy from the lower atmosphere to coronal heights. This result is consistent with the analytical estimates of \citet{chae_lee2023}, in which low-frequency upward transmission remains limited, and with numerical studies showing that steep Alfv\'en speed gradients strongly reflect low-frequency waves \citep[e.g.,][]{soler_etal2017, soler_etal2019}.

The comparison between the FAL-C and FAL-P cases further shows that the transmission cannot be interpreted using the cutoff frequency alone. The FAL-P model has a larger characteristic cutoff frequency than the FAL-C model, and its transmission curve rises toward higher values at higher frequencies. However, the FAL-P model also has a slightly smaller total dimensionless Alfv\'enic thickness. This smaller effective thickness corresponds to a weaker barrier to low-frequency transmission, consistent with the higher transmission of FAL-P in the low-frequency limit. At higher frequencies, the transmission also depends on how the Alfv\'en speed varies within the atmosphere. Thus, the relative transmission between the two atmospheric models should be interpreted in terms of the cutoff-related structure, the dimensionless thickness, and the internal Alfv\'en speed profile.

A useful aspect of the present formulation is that it provides a height dependent and physically interpretable view of the transmission process. The cumulative transmission analysis shows that the strongest reduction of upward transmission occurs near the upper chromosphere and transition region, where the Alfv\'en speed changes rapidly. This highlights the importance of the upper chromosphere and transition region in regulating the overall transmission of low-frequency Alfv\'en waves.

The reflection-controlled transmission obtained here can be compared with previous numerical studies that included both reflection and dissipation. \citet{soler_etal2017} found that torsional Alfv\'en waves in expanding flux tubes show different frequency regimes: low-frequency waves are mainly reflected, intermediate-frequency waves are preferentially transmitted, and high-frequency waves are damped in the chromosphere. \citet{soler_etal2019} further showed that, for a broadband photospheric driver, only a small fraction of the injected wave flux reaches coronal heights. They also found that the frequency range of efficient transmission depends on the magnetic field strength and flux tube expansion. Our results are qualitatively consistent with this picture. The stronger-field FAL-P case has a larger characteristic cutoff frequency and a transmission curve shifted toward higher frequencies. However, the comparison is not one-to-one, because the present model isolates reflection-controlled transmission and does not include dissipative losses or full flux tube dynamics.

The connection with recent observations is also important. \citet{morton_soler2025} analyzed the coronal Alfv\'enic wave power spectrum using DKIST/Cryo-NIRSP observations. Their results support a scenario in which Alfv\'enic waves are excited by photospheric convective motions and are modified during propagation through the lower atmosphere. In this interpretation, low-frequency waves are affected by reflection at the transition region, while higher-frequency waves are significantly damped in the partially ionized chromosphere. The present model provides a complementary theoretical framework for this picture by isolating the reflection part of the problem. In particular, our cumulative transmission analysis shows how the lower atmosphere can act as a frequency-dependent reflection filter before waves reach coronal heights.

The reflected component may also be important for chromospheric energy balance. A small upward transmission does not mean that the non-transmitted wave energy simply disappears from the system. In the present reflection-only model, the non-transmitted part corresponds to wave energy reflected back toward lower heights. Such downward or counter-propagating wave components may enhance the local wave energy density in the chromosphere and contribute to turbulence, nonlinear interactions, or wave-driven ponderomotive effects. This point is consistent with observational evidence for coexisting outward and inward propagating Alfv\'enic waves in open coronal regions \citep[e.g.,][]{morton_etal2015} and with models in which reflected waves contribute to Alfv\'enic turbulence and wave-driven heating \citep[e.g.,][]{matthaeus_etal1999, cranmer_etal2007}.

In this context, \citet{verdini_grappin_velli2012} modeled turbulence and energy leakage in coupled atmospheric and coronal loop systems, while \citet{verdini_etal2012_spectrum} studied reflection and nonlinear spectral evolution in the solar wind. 
These studies illustrate how reflected waves can participate in nonlinear interactions that modify wave energy transport. Our model does not include turbulence or dissipation. The calculated transmission therefore measures the effect of reflection alone, rather than the net wave energy available after dissipative losses.

The height dependent transmission also has a possible implication for abundance fractionation. In the ponderomotive-force model of the FIP effect, Alfv\'enic waves propagating through or reflecting from the chromosphere can exert a force on ions but not on neutrals, leading to ion-neutral separation in the partially ionized chromosphere \citep{laming2004, laming2015}. The strong sensitivity of transmission to the upper chromosphere and transition region is relevant to these models, although the local wave amplitudes and their gradients are needed to determine the ponderomotive force. Recent observations of chromospheric Alfv\'en wave reflection have also been discussed in this context \citep{murabito_etal2024}. The present model does not calculate elemental fractionation directly, because this would require the wave electric-field amplitude, ionization balance, collision rates, and plasma flows. 

The present study has two main limitations. First, the calculations do not directly compare open and closed magnetic topologies, because both the FAL-C and FAL-P cases are treated as vertical field configurations. Thus, the present results focus on the effect of atmospheric stratification on reflection controlled transmission, but do not include field line connectivity, full flux tube dynamics, or closed loop geometry. These effects may modify the Alfv\'en speed profile, the effective cutoff structure, and the total dimensionless Alfv\'enic thickness along the actual propagation path.

Second, dissipative processes such as Ohmic diffusion, Cowling diffusion, ion-neutral damping, and phase mixing are not included. These effects are expected to be especially important at higher frequencies. Therefore, the transmission values obtained here should be interpreted as reflection controlled estimates, rather than as the final coronal energy flux after all dissipative losses are included. Despite neglecting turbulence and dissipation, the present model provides a simple framework for interpreting reflection and transmission in atmospheres with different density and magnetic field profiles and the resulting Alfv\'en speed variations.

%

%

%

%
\begin{acks}
This work was supported by the National Research Foundation of Korea (NRF) grant funded by the Korea government (MSIT) (No. RS-2025-23523356).
\end{acks}

\begin{authorcontribution}
K.-S. L. implemented the multi-layer model, performed the calculations, prepared the figures, and wrote the initial manuscript. J. C. contributed to the theoretical formulation of the model, the interpretation of the results, and revision of the manuscript. S. K. reviewed the manuscript and suggested relevant literature. All authors reviewed and approved the final manuscript.
\end{authorcontribution}
\begin{fundinginformation}
National Research Foundation of Korea (NRF), funded by the Korea government (MSIT), grant No. RS-2025-23523356.
\end{fundinginformation}
\begin{dataavailability}
The atmospheric model data used in this study are based on the FAL-C and FAL-P semi-empirical models of Fontenla, Avrett, and Loeser (1993). The datasets and analysis scripts generated during the current study are available from the corresponding author upon reasonable request.
\end{dataavailability}
\begin{ethics}
\begin{conflict}
The authors declare that they have no conflicts of interest.
\end{conflict}
\end{ethics}

%
%
\bibliographystyle{spr-mp-sola}
\bibliography{multi_alfven_transmission}  
%
%
%
%

\end{document}